%% file: main.tex
\documentclass[opre,nonblindrev]{informs_bl}
\usepackage{natbib}
\bibpunct[, ]{(}{)}{,}{a}{}{,}
\def\bibfont{\small}
\def\bibsep{\smallskipamount}
\def\bibhang{24pt}

\usepackage[colorlinks=true,linkcolor=blue,citecolor=black,urlcolor=blue,
  pdfauthor={Arghya Chakraborty and Varun Gupta},
  pdftitle={Optimal Guarantees for Online Bipartite Matching under Arrival-Time Incentive Compatibility}]{hyperref}
\OneAndAHalfSpacedXI
\TheoremsNumberedThrough
\EquationsNumberedThrough
\let\informsproof\proof
\let\endinformsproof\endproof
\renewenvironment{proof}[1][Proof]{\informsproof{#1.}}{\unskip\nobreak\hfill\ensuremath{\square}\endinformsproof}
\newcommand{\E}{\mathbb E}
\newcommand{\OPT}{\mathsf{OPT}}
\begin{document}
\RUNAUTHOR{Chakraborty and Gupta}
\RUNTITLE{Arrival-Time Incentive Compatibility in Online Bipartite Matching}
\TITLE{Optimal Guarantees for Online Bipartite Matching under Arrival-Time Incentive Compatibility}
\ARTICLEAUTHORS{
\AUTHOR{Arghya Chakraborty}
\AFF{Tata Institute of Fundamental Research, India, \EMAIL{arghya314@yahoo.com}}
\AUTHOR{Varun Gupta}
\AFF{University of Utah, Salt Lake City, Utah, \EMAIL{varun.gupta@eccles.utah.edu}}}
\ABSTRACT{We study the random-order edge-weighted online bipartite matching problem. A bipartite graph $G=(L,R,E)$ and its nonnegative edge weights are fixed. The platform knows the set $L$ of servers and the number of users in $R$. Users arrive in a uniformly random order, and the weights of the edges incident to the new user are revealed on arrival. The platform must immediately match the new user to a free server or leave it unmatched, with the aim of maximizing the weight of the final matching.

Like the classical secretary problem, the optimal $1/e$-competitive algorithm for random-order edge-weighted bipartite matching rejects an initial sample of users, and uses the observed rewards to decide which later matches to make. A user who knows that their arrival position lies in this initial sampling phase therefore have an incentive to delay their arrival. To remove this incentive, \citet{bjs} introduced \emph{arrival-time incentive compatibility (IC)} for the secretary problem, requiring that \textbf{ex-ante} every arrival position have the same probability of selection. Via a linear programming formulation of this problem, they showed the optimal probability of hiring the best candidate approaches $1-1/\sqrt{2}$ when hiring is optional, and $1/4$ when hiring is required. For the edge-weighted bipartite matching problem, the current state of the art is the work of \cite{wine} which obtains a competitive ratio of $0.162$ when the cardinality of $L$ and $R$ are the same, and $0.0231$ in the general case, leaving open the question of whether the competitive ratio of \citet{bjs} extend to edge-weighted bipartite matching.

We answer that question affirmatively in this paper. We propose a transportation LP based matching algorithm that earn at least $1-1/\sqrt{2}$ of the offline optimum in expectation, or at least $1/4$ if it must use every server, while maintaining arrival time incentive compatibility. In fact our algorithm satisfies an even stronger condition that we call \emph{position--server fairness} -- for every arrival position $t$ and every server $j$, the probability that an arrival at position $t$ is matched to server $j$ is the same for all $t,j$. We prove that among algorithms satisfying this stronger requirement, our algorithm attains the optimal worst-case ratio for every fixed market size.

Finally, we conduct numerical experiment to compare the performance of our algorithm with the algorithm of \citet{wine}. The latter outperforms when each server has a different high-value user, or when the market is balanced. For imbalanced markets and when users compete for a common high-value server, our transportation LP based algorithm earns more.}

\KEYWORDS{online bipartite matching, random-order model, arrival-time incentive compatibility, secretary problem, online allocation}
\maketitle
\input{introduction}
\input{wine}
\input{method}
\input{upper}
\input{capacities}
\input{experiments}
\bibliographystyle{ormsv080}
\bibliography{references}
\input{appendix.tex}
\end{document}

%% file: introduction.tex
\section{Introduction}

Consider a platform that matches arriving passengers to a pool of drivers. A passenger may be willing to ride with any available driver, even though the platform's cost or revenue depends on which driver makes the trip. With advance knowledge of the demand from users, the platform can compute a maximum-weight matching and use it to guide its decisions. In the absence of this information, the platform faces a tradeoff -- matching a driver to a passenger who arrives early may cause the platform to forgo a higher reward from matching that driver to a passenger who arrives later. With the motivation of designing algorithms which are practically useful, this problem of online edge-weighted bipartite matching has been studied under various assumptions, such as with \textit{i.i.d.} stochastic demand (known or unknown), and random order arrivals. Our focus is the latter model

The \textit{random-order edge-weighted online bipartite matching} problem generalizes the classical secretary problem, in which an employer has one position to fill. The classical secretary algorithm rejects the first $1/e$ fraction of candidates and then hires the first candidate who is better than everyone in the sample. Its probability of hiring the best candidate approaches $1/e$ as the number of candidates grows. For random-order bipartite matching, \citet{krtv} provide an elegant generalization of this secretary algorithm, and guarantee a $1/e$ fraction of the offline optimum in expectation by a similar. The algorithm of \citet{krtv} rejects an initial sample, and then computes, at each subsequent arrival, a maximum-weight matching between all servers and all users seen so far. If this matching pairs the current user with a server that is still free, they make that match.

Consider now a passenger who can choose when to request a ride. A request made during the initial sampling phase will be rejected regardless of which drivers are available, so the passenger has an incentive to wait until the sampling phase ends. To eliminate this incentive, \citet{bjs} introduced \emph{arrival-time incentive compatibility (IC)} for the secretary problem, requiring every arrival position to offer the same probability of selection. A useful interpretation of this condition is that the each candidate has a uniform prior over their rank among the $n$ candidates, and under this ex-ante setting, does not prefer any arrival position over another. \citet{bjs} showed that an arrival-time IC secretary algorithm can select the best of $n$ candidates with probability approaching $1-1/\sqrt 2$ when hiring is optional and $1/4$ when hiring is required.

\citet{wine} extended the study of arrival-time IC to bipartite matching. The interpretation of the IC condition in the bipartite setting is that there is a known edge-weighted bipartite graph between servers and request. Users (or agents) know the graph, but have a uniform prior over which request they will be mapped to. Under this \textit{ex-ante} prior, IC guarantees that they have no incentive to prefer one arrival position over another if they only care about being matched. The algorithm of \citet{wine}, which we call \emph{Block-Secretary}, divides the arrivals into blocks. After an initial sampling phase, during which the arrivals are matched at random instead of being rejected, it uses maximum-weight matchings to score the users within each block and an incentive-compatible secretary rule to select at most one of them. For $m$ servers and $n=km$ users, with $k$ a positive integer, their guarantee is $c_k-O(1/\sqrt{m})$, where $c_1\simeq0.162$ and $c_k$ approaches $0.0231$ as $k$ grows. This leaves open whether the secretary guarantees of $1-1/\sqrt{2}$ and $1/4$ extend to the entire matching. We show that both guarantees hold even if the platform promises equal access to each particular server.

An attractive feature of our algorithm is that it offers a stronger guarantee which we call \emph{position--server fairness}. Extending the IC interpretation, we now imagine that an agent in addition to desiring being matched, also has a utility they derive from getting matched to server $i$ (this utility is not part of the platform's objective, but only enters the agents' incentive). The position--server fairness condition guarantees that for any server $i$, the arriving user at each position $t$ has the same probability of getting matched. Therefore even under this model of user preferences, there is no incentive to choose one arrival position over another.

\paragraph{Main contributions.}
\begin{itemize}
\item \textbf{Arrival-time IC algorithm for online edge-weighted matching.}
Our algorithm, the \emph{dummy-server scaled LP}, begins by augmenting the set of servers with zero-reward `dummy' servers. At each arrival, we solve a scaled max-weight transportation LP between the users seen so far and the servers which are still available (our algorithm differs from the existing algorithms in this regard). We then use the fractional matching of the current user to execute a match. A user matched to a real server is considered matched, and a user matched to a dummy server is considered unmatched. Denoting by $D$ the total number of real and dummy servers, we show that, for any given server $j$, the probability of a match to that server is $1/D$ at every arrival position. At the optimal choice of $D$, our algorithm is $1-1/\sqrt{2}\simeq0.293$-competitive to the offline optimum in expectation on every complete instance with $m$ servers and $n \geq m$ users. If all real servers must be used (analogous to `must hire' in classical secretary), taking $D=n$ guarantees at least $1/4$ of the optimum. We also show that in the `$b$-matching' extension, where each server $i$ has a capacity of $B_i$ units, the same construction gives a guarantee of at least $1-\pi/(2\sqrt{B_{\min}})$, where $B_{\min} = \min_{i \in [m]} B_i$ is the smallest capacity and total capacity is at most $n$.

\item \textbf{Sharp guarantees for each market size.}
For every fixed $(m,n)$, we determine the optimal worst-case ratio under position--server fairness. We first show the best ratio when the probability $p$ with which each real server is matched to every position on every instance is fixed. We then consider the setting where the matching probability is allowed to depend on both the server and the instance. Even with this freedom, a platform cannot improve on the best choice of $D$ in the dummy-server scaled LP. The upper bound is obtained by considering instances where only one server can earn a positive reward. Equal access to this server reduces to arrival-time IC rule for the classical secretary problem, for which we pin down the worst-case ratio for matching rules that can use the observed numerical weights. Under ordinary arrival-time IC, the one-server case shows that the constants $1-1/\sqrt{2}$ and $1/4$ are sharp uniformly over market sizes. The optimal ratio under ordinary arrival-time IC for balanced markets remains open.

\item \textbf{Numerical experiments.}
We consider extensive numerical experiments to compare the performance of our algorithm with the IC algorithm of \cite{wine} (which we call \textit{Block-Secretary} henceforth). We find that Block-Secretary earns a higher reward on average when each server has a different high-value user. When users compete for a common high-value server, Block-Secretary earns more in balanced market, and the our dummy-server scaled LP algorithm earns more in imbalanced markets. We also compare these two policies with the dummy-server scaled LP at its worst-case-optimal choice of $D$, the $1/e$ matching algorithm of \citet{krtv}, and the scaled packing LP of \citet{pbd}. Across 270 reward matrices, we measure expected reward, the number of users served, and the variation in service probability across arrival positions.
\end{itemize}

\paragraph{Paper outline.}
Section~\ref{sec:model} defines the model more formally, the fairness requirements, and some algorithmic ingredients of \citet{krtv,pbd} and the Block-Secretary algorithm of \citet{wine}. Section~\ref{core:sec:algorithm} presents our dummy-server scaled LP and proves its competitive ratio and fairness guarantees. In Section~\ref{core:sec:upper} we prove optimality under position--server fairness. Section~\ref{cap:sec} extends the analysis to servers with multiple units of capacity, and Section~\ref{sec:experiments} presents the experiments.

\subsection{Related work}

\paragraph{Online matching under adversarial and random arrival orders.}
In the classical online bipartite matching problem, the objective is to match as many users as possible along feasible edges. When users arrive in adversarial order, the \textsc{Ranking} algorithm of \citet{kvv} attains the optimal competitive ratio of $1-1/e$. \citet{aggarwal} obtain the same ratio when the reward of a match depends only on the offline vertex. When the reward depends on both endpoints, one way to obtain guarantees under adversarial arrivals is to allow \emph{free disposal}, under which a server can accept several users and only the largest reward it receives counts toward the objective \citep{fahrbach}. In our model, matching a server to a user makes it unavailable to all subsequent users.

A different way to obtain guarantees is to assume that the instance is fixed and the users arrive in uniformly random order. For unweighted matching, \citet{mahdianyan} show that random order improves the guarantee of \textsc{Ranking} itself. For edge-weighted matching with irrevocable decisions, \citet{korulapal} give a $1/8$ guarantee and \citet{krtv} attain the optimal ratio of $1/e$. The latter algorithm uses the initial arrivals as a sample to guide later matches. If the platform must serve everyone in a balanced market, \citet{huzhang} instead match the initial arrivals to uniformly random free servers. For a later arrival they compute a tentative match using all the servers and all the users seen so far, and use a uniformly random free server if her tentative server has already been taken. \citet{goyal} obtain an asymptotic guarantee of $1/5.46$ for the unit-capacity case with a different sampling cutoff. Serving everyone equalizes service probabilities, but the choice of server can still depend on when a user arrives.

\paragraph{Arrival-time incentives and fairness.}
\citet{bjs} characterize secretary rules that give every position the same probability of selection and determine the resulting loss in the probability of hiring the best candidate. \citet{wine} extend this question to edge-weighted matching. When there are more users than servers, their Block-Secretary algorithm combines within-block selection with a rule for choosing each selected user's server. They also show that permitting infeasible pairs rules out a constant guarantee under arrival-time IC. Although an infeasible edge and an edge of weight zero both contribute nothing to the offline optimum, the platform can use a zero-weight edge to give a user service. We study the complete-graph model and ask how much reward a platform can earn while offering every position equal access to each particular server.

Other fairness requirements compare different probabilities. In the prophet setting, where candidate values are independent draws from known distributions, the time-independent fairness condition of \citet{arseniskleinberg} fixes a candidate and her realized value and requires her hiring probability to be the same under every arrival order. Here we fix the instance and average over the identity of the user occupying a given position. The distinction also matters for fairness across groups. \citet{correa} study online selection with candidates from several groups. In their prophet model the platform must select from each group with a prescribed probability. In matching markets with stationary arrivals, \citet{magroup} study the minimum service rate across groups of arriving users, and \citet{maxu} study the minimum matching rate across user types. To see why equal access across positions need not equalize access across types, consider one server and two users of different types arriving in random order. A rule that always serves the user of the first type gives each position probability $1/2$ of service, even though the other type is never served. \citet{hosseini} study fairness on the other side of the market, where the question is whether classes of offline agents receive equitable shares of the arriving items.

The decision made by a strategic user also distinguishes our problem from incentivized exploration. In the bandit model of \citet{mansourexplore}, a platform recommends actions and must give each agent an incentive to follow her recommendation while the platform learns their rewards. \citet{ngoexplore} study when participants on both sides of a matching market will accept their recommended partners. The decision we study is when to enter the market. A passenger can have an incentive to wait even if she would accept any driver the platform offers her.

\paragraph{Packing LPs and server capacities.}
In the AdWords model of \citet{adwords}, an arriving query can earn different bids from different advertisers, each of whom has a budget. The random-order packing algorithm of \citet{pbd} scales each resource capacity by the fraction of arrivals seen so far and solves the resulting prefix LP. In its specialization to unit-capacity matching, the LP includes every original server, so a proposal can fail because its server has already been used. Our LP includes only free real and dummy servers. It sets their row sums so that each free server is equally likely to be matched at the current position. For random-order edge-weighted matching, \citet{chan} use a multiple-choice secretary rule to obtain a ratio of $1-O(1/\sqrt{K})$ when every server has capacity at least $K$. Section~\ref{cap:sec} obtains the same order of approximation while also guaranteeing equal access to each server across positions.

\paragraph{Stochastic matching and transportation plans.}
When users are independent draws from a known distribution, the platform can use that distribution before it sees its first user. For unweighted matching, \citet{feldman} plan matches using the expected numbers of users of each type, and \citet{manshadi} use statistics of offline optimal matchings computed on sampled instances. For edge-weighted matching with integral expected arrival counts for each type, \citet{brubach} give a $0.705$ guarantee. These guarantees average over the draw of the users. Our competitive ratio is required to hold for each fixed set of users and edge weights.

Transportation plans have also been used to choose partners in stochastic matching. In the perfect matching problem with known i.i.d.\ arrivals, DISPATCH \citep{dispatch} draws a preferred worker from a transportation plan and uses a random free worker if the preferred one is unavailable. In metric matching, Fair-Bias \citep{fairbias} couples the known arrival distribution with the uniform distribution over free servers. For an unknown i.i.d.\ distribution, \citet{harada} first couples the observed users with a uniform draw from the original servers, then runs Fair-Bias using the sampled server as the request. Empirical-Fair-Bias, proposed by \citet{fmv}, takes a more direct approach. At each arrival it computes a minimum-cost coupling of the empirical distribution of all requests seen so far, including the current one, with the uniform distribution on the free servers. It then draws a server conditional on the current request.

To see the connection with our LP, take a balanced market without dummy servers and let the reward of a match be $C-d(u,v)$, where $C$ is a constant and $d$ is a distance. Every feasible coupling has total mass one, so maximizing its reward gives the same optimization problem as minimizing its cost, with repeated request locations represented by their empirical frequencies. \citet{fmv} prove the corresponding uniformity property for the free servers and use it to bound expected metric cost under i.i.d.\ arrivals. We allow arbitrary nonnegative edge rewards and use dummy servers to control the probability of service. In addition, we show that our algorithm is optimal under the stronger position-server fairness condition.

\citet{kumar-dark} studies dynamic matching with unknown i.i.d.\ supply and demand features and develops an algorithm ROAR (Resample-Optimize-Assign-Repeat). To bound the regret of the algorithm, they fix the realized market and show that, conditional on the unordered set of users seen so far, every subset of servers of the remaining size is equally likely to be free. Lemma~\ref{core:lem:availability} establishes the same property for the dummy-server scaled LP, and is key to proving position-server fairness and to bound the expected reward.

\section{Model and Preliminaries}
\label{sec:model}

An instance $G$ consists of a set $L$ of $m$ offline servers, a set $R$ of $n$ online users, and a nonnegative reward $w(u,v)$ for every pair $(u,v)\in L\times R$, where $1\le m\le n$. The platform knows $L$ and $n$ before arrivals begin. The users arrive in a uniformly random order $(r_1,\ldots,r_n)$. At position $t$, the platform learns the identity of $r_t$ and the reward it would earn by matching the user to each server. It must immediately match the user to an unused server or leave it unmatched. We assume that the bipartite graph is complete, that is every (server, user) pair is feasible. \citep{wine} show that no constant competitive is possible without this assumption. We write $w(\mathcal A,G)$ for the total weight of the matches made by an algorithm $\mathcal A$ and $\OPT(G)$ for the maximum weight of an offline matching. For a fixed market size $(m,n)$, the competitive ratio of $\mathcal A$ is the largest $c$ for which $\E[w(\mathcal A,G)]\ge c\,\OPT(G)$ on every instance $G$ of that size.

Fix an instance $G$ and an algorithm $\mathcal A$. Let $p_{tj}(G)$ be the probability that the user in position $t$ is matched to server $j\in L$, where the probability is over the arrival order and the algorithm's random choices. In particular, we fix the position, and then average over the identity of the user who occupies it. The probability of service at position $t$ is then $p_t(G)=\sum_{j\in L}p_{tj}(G)$. The algorithm satisfies \emph{arrival-time IC} if $p_t(G)$ is the same at every position on each instance. For the incentive interpretation, suppose a user chooses their position before learning their type, with each member of $R$ equally likely to represent them. Their chance of service at position $t$ is then $p_t(G)$, so they cannot improve it by changing positions.

An algorithm satisfies \emph{position-server fairness} if, for every instance $G$ and server $j\in L$, there is a probability $p_j(G)$ such that $p_{tj}(G)=p_j(G)$ for every $t$. It is easy to see that this condition implies arrival-time IC (by summing over servers). This condition allows a user to assign heterogeneous values to being matched with different servers (but these values do not enter the platform's objective, and hence the competitive analysis). For a user who values server $j$ at $a_j$ gets an ex ante expected utility at position $t$ of $\sum_{j\in L}a_j p_{tj}(G)$, which is independent of $t$ under the position-server fairness condition. We omit $G$ from the notation when the instance is clear.

%% file: wine.tex
\subsection{Algorithms ingredients for random-order matching}
\label{sec:wine-baseline}

\paragraph{The $1/e$ sample-and-match algorithm \citep{krtv}.}
The $1/e$-comptetitive algorithm of \citet{krtv} observes the first $\lfloor n/e\rfloor$ users
and leaves them unmatched. For each subsequent arrival $r_t$, it computes
a maximum-weight matching between the users seen so far, including those
in the sample, and the \textit{full set of servers}. If the edge incident to $r_t$ in this matching is available (called `tentative' edge) then the algorithm makes the match, otherwise
it leaves $r_t$ unmatched. Intuitively, the early users help determine the amount of congestion for servers and `protect' them for future arrivals. to propose to
$r_t$ even though their own decisions are final. 

\paragraph{Block-Secretary \citep{wine}.}
Consider the setting $n=km$. The algorithm of \citet{wine} divides the arrivals into $m$
blocks of $k$ users and selects at most one user per block. In the
initial blocks, whenever it makes a match, it chooses a position within the block, and a
free server uniformly at random. In a later block $b$, it computes a
maximum-weight matching of size $b$ between \textit{all servers} and the users
in earlier blocks together with the current user. The `score' of a user is the
weight of their tentative edge, or zero if they are unmatched in the maximum-weight matching computed for them. Crucially, a user's score does not depend on their arrival position within their block. The algorithm runs an instance of IC secretary rule \citep{bjs} within each block, using these scores as the weight of the candidates, and guaranteeing every position in the block the same selection probability. A selected user receives her tentative server if it exists and is free, and a uniformly chosen free server otherwise.

\paragraph{Primal Beats Dual \citep{pbd}.}
Unlike the algorithms above which treat initial arrivals differently (either discarding them or matching them randomly), the algorithm of \citet{pbd} solves a scaled packing LP at every arrival. At position $t$, they compute a maximum-weight fractional matching between the first $t$ users and \textit{all
original servers}, including servers already used. Each user has capacity
one, and each server's capacity is scaled to $t/n$ to create a balanced graph. The algorithm uses
the current user's fractional matching weights to sample at most
one server. If no server is proposed or the proposed server is already used, the user goes unmatched. Otherwise, the algorithm makes the match.

The key distinction of our algorithm from all of the algorithm above is that while we also solve a max-weight transportation problem to find a fractional/tentative matching for the new arrival, we only use the servers (real and dummy) that are available and therefore can execute the tentative match. If the tentative match is with a dummy server, it amounts to leaving the user unmatched.

%% file: method.tex
\section{The dummy-server scaled LP}
\label{core:sec:algorithm}

As previewed in the previous section, our algorithm proceeds by solving a maximum weight fractional matching linear program between the set of users who have arrived by the current time and the servers which are still available to be matched. When the current user has small edge weights at all the free servers,
we would wish to leave the user unmatched and protect servers
for later arrivals. We give the LP this option by introducing \textit{dummy} servers. Before the first arrival, we choose an integer $D\ge n$ and
augment set of servers with $D-m$ dummy servers, each with an edge of weight zero to every
user. A subsequent match to a real
server based on the fractional matching solution serves the user, while a match to a dummy server leaves the
user unserved. When $D=n$, the $n$ arrivals use all $D$ servers, and therefore every real server (our must match result). Choosing $D>n$ allows some real servers to
remain unused and a higher competitive ratio.

\paragraph{The matching algorithm.}
Let $\widetilde L$ be the set of all $D$ servers. At position $t$, let
$S_t=\{r_1,\ldots,r_t\}$ be the unordered set of users seen so far,
and let $\widetilde F_t$ be the set of servers still free just before
the match. Since every arrival is matched to some server in $\widetilde L$, $h_t=|\widetilde F_t|=D-t+1$.

We introduce a variable $x_{uv}$ for each $v\in S_t$ and $u\in\widetilde F_t$. Intuitively, $x_{uv}$ is the
probability of matching $v$ to $u$ if $v$ is
the current user. Each user $v \in S_t$ is assigned a demand of 1, for a total demand of $t$. Since we have $h_t$ available servers, we scale the capacity of each available server to $t/h_t$. This ensures that under any feasible solution, each
of the $h_t$ free servers is used with probability $1/h_t$, and drives the key Lemma~\ref{core:lem:availability} on showing that conditioned on the unordered set $S_t$ of revealed users, the distribution of available free servers is a uniform $h_{t+1}$ size subset of $\widetilde L$. This is where the scaling
differs from that of \citet{pbd}, whose LP places an upper bound of
$t/n$ on the row sum of each original server.

We therefore solve the following transportation LP:
\begin{equation}
\label{core:eq:augmented-prefix}
\begin{aligned}
 \max_{x\ge 0}\quad
   &\frac{1}{t}\sum_{u\in\widetilde F_t}\sum_{v\in S_t}w(u,v)x_{uv}\\
 \text{subject to}\quad
   &\sum_{u\in\widetilde F_t}x_{uv}=1 &&(v\in S_t),\\
   &\sum_{v\in S_t}x_{uv}=t/h_t &&(u\in\widetilde F_t).
\end{aligned}
\end{equation}
A feasible plan always exists, since $x_{uv}=1/h_t$ satisfies both
sets of constraints. To break ties, we fix an ordering of the entries
by vertex labels, with all real-server entries first, and take the
lexicographically largest optimal plan. Thus the plan depends only on
the two sets $S_t$ and $\widetilde F_t$ and their edge weights. Using
fresh randomness, we draw a server $u$ with probability $x_{u r_t}$,
match $r_t$ to $u$, and remove $u$ from the free set.

For example, suppose $D=4$ and only one of the three servers still
free at $t=2$ is real. The row for this server must sum to $2/3$.
If the two users in the prefix have different weights at the real
server, the LP puts the entire $2/3$ on the user with the larger
weight. Thus the real server is used only when that user arrives
second. Averaging over which of the two users arrived second gives
probability $(1/2)(2/3)=1/3$ of using the real server, as required.

\paragraph{Matching probabilities and reward.}
 In Section~\ref{core:sec:availability}, we show that,
conditional on any unordered prefix $S_t$, each particular server is
still free with probability $h_t/D$. Its probability of being matched
at position $t$ is therefore $(h_t/D)(1/h_t)=1/D$, as desired. To
state the reward guarantee in terms of this matching probability,
define
\begin{equation}
\label{core:eq:scalar}
  \rho_n(p)=\frac{1}{n}\sum_{t=1}^n
  \min\{tp,\,1-(t-1)p\},\qquad 0\le p\le 1/n.
\end{equation}

\begin{theorem}
\label{core:thm:main}
Fix $1\le m\le n$ and an integer $D\ge n$. On every instance,
conditional on any unordered prefix $S_t$, the dummy-server scaled
LP matches the user at position $t$ to each particular server, real
or dummy, with probability $1/D$. Hence the probability of service at
each position is $m/D$. For this market size, the worst-case
competitive ratio of the algorithm is exactly
\begin{equation}
\label{core:eq:guarantee}
  \rho_n(1/D)=\frac{1}{nD}\sum_{t=1}^n\min\{t,D-t+1\}.
\end{equation}
\end{theorem}

Averaging over the unordered prefix in Theorem~\ref{core:thm:main}
gives $p_{tj}(G)=1/D$ for every position $t$ and every real server $j$.
Thus the dummy-server scaled LP satisfies position--server fairness.
Summing over the $m$ real servers gives $p_t(G)=m/D$ at every position,
so the algorithm also satisfies arrival-time IC.

\subsection{Conditional distribution of the free servers}
\label{core:sec:availability}

The matching decisions before $t$ depend on the users who arrived
before $r_t$. In principle, knowing which servers remain free could
therefore reveal which member of $S_t$ arrived last. The following
lemma shows that in fact, the distribution of free servers is the same irrespective of which user in $S_t$ is the last arrival. This will give both the matching probabilities in the theorem
and the probability that an edge of the offline optimum is still
available to the LP.

\begin{lemma}[Conditional availability]
\label{core:lem:availability}
Let $S_0=\varnothing$. For $1\le t\le n$, condition on any unordered
prefix $S_t=S$. Then, just before the match, $\widetilde F_t$ is uniform among
the $(D-t+1)$-element subsets of $\widetilde L$. Further, conditioned on $\widetilde F_t$ (the set of free servers), or  $F_t = \widetilde F_t \cap L$ (the available real servers), the current user is uniform
on $S$. After the match, conditional on $S_t=S$, the free set
$\widetilde F_{t+1}$ is uniform among the $(D-t)$-element subsets of
$\widetilde L$. 
\end{lemma}

\begin{proof}
At $t=0$, all $D$ servers are free. Fix $t\ge 1$ and write $h=D-t+1$.
Our induction hypothesis is that for every possible prefix of size
$t-1$, conditional on that prefix, the servers left free form a uniform
$h$-element subset of $\widetilde L$. We now condition on $S_t=S$ for
a fixed $t$-element set $S\subseteq R$.

Fix $v\in S$. If $S_t=S$ and $r_t=v$, the previous prefix is $T=S\setminus\{v\}$.
Given $S_{t-1}=T$, the order of the users in $T$ is uniform and independent
of which user outside $T$ arrives next. The free set $\widetilde F_t$
depends only on that earlier order and the algorithm's random choices
through round $t-1$, which use randomness independent of the arrival
permutation. Thus, once we condition on $S_{t-1}=T$, learning that
$v$ arrives next does not change the distribution of $\widetilde F_t$.
By the induction hypothesis, for every $h$-element set
$H\subseteq\widetilde L$,
\[
  \Pr(\widetilde F_t=H\mid S_t=S,r_t=v)
  =\Pr(\widetilde F_t=H\mid S_{t-1}=T)
  =\binom{D}{h}^{-1}.
\]
The right-hand side is the same for every $v\in S$. Given $S_t=S$,
each such $v$ has probability $1/t$ of arriving last, so
\[
  \Pr(r_t=v,\,\widetilde F_t=H\mid S_t=S)
  =\frac1t\binom{D}{h}^{-1}.
\]
Summing over $v\in S$ gives $\Pr(\widetilde F_t=H\mid S_t=S)
=\binom{D}{h}^{-1}$. Dividing by this probability gives
$\Pr(r_t=v\mid S_t=S,\widetilde F_t=H)=1/t$. The same holds if we
observe only the real free set $F_t$, by averaging over the sets $H$
that have this real part.

It remains to determine which servers are free after the match. Given
$S_t=S$ and $\widetilde F_t=H$, the plan $x$ is fixed. Averaging over
the $t$ equally likely current users, we find that each $u\in H$ is
matched with probability
\[
  \Pr(u\text{ is matched at }t\mid S_t=S,\widetilde F_t=H)
  =\frac1t\sum_{v\in S}x_{uv}=\frac1h.
\]
Now fix any $(h-1)$-element set $K\subseteq\widetilde L$. To leave
exactly $K$ free, the algorithm must start from $K\cup\{u\}$ and match
$u$, for some $u\in\widetilde L\setminus K$. There are $D-h+1$ such
servers, so
\[
  \Pr(\widetilde F_{t+1}=K\mid S_t=S)
  =\frac{D-h+1}{h\binom{D}{h}}
  =\binom{D}{h-1}^{-1}.
\]
Since $h-1=D-t$, this proves the induction step.
\end{proof}

To obtain the matching probabilities in Theorem~\ref{core:thm:main},
fix $S_t=S$ and a server $u$. The $h_t$ free servers form a uniform
subset of the $D$ servers, so $u$ is free with probability $h_t/D$.
Whenever it is free, the row sum gives it
probability $1/h_t$ of being matched, for every possible free set
containing $u$. Multiplying the two gives $1/D$, and further summing over the $m$ real servers gives the service probability $m/D$.

\subsection{Competitive analysis of dummy-server scaled LP}
\label{core:sec:reward}

\begin{proof}[Proof of the reward claim in Theorem~\ref{core:thm:main}]
Fix an instance $G$ and an offline optimal matching $M^\star$ of weight
$\OPT$. We compare the LP's reward at each round with the weight of
those edges in $M^\star$ whose users have arrived and whose servers
are still free.

Fix a round $t$ and condition on $S_t=S$ and $\widetilde F_t=H$, which also fixes the solution $x$ to the transportation LP. By Lemma~\ref{core:lem:availability},
each $v\in S$ is current with probability $1/t$. If $v$ is current,
the algorithm matches it to $u\in H$ with probability $x_{uv}$.
Thus $q_{uv}=x_{uv}/t$ is the conditional probability of matching
$v$ to $u$ in this round. Writing $Z_t$ for the reward at $t$, we have
\begin{equation}
\label{core:eq:currentvalue}
  \E[Z_t\mid S_t=S,\widetilde F_t=H]
  =\sum_{u\in H}\sum_{v\in S}w(u,v)q_{uv}.
\end{equation}
Dividing the constraints of~\eqref{core:eq:augmented-prefix} by $t$
shows that $q$ maximizes this sum over all nonnegative matrices with
row sums $1/h_t$ and column sums $1/t$.

Let $M_t^\star=M^\star\cap(H\times S)$ be the edges of the offline
optimum present in the LP. A single entry of $q$ can be at most
$a_t=\min\{1/h_t,1/t\}$, the smaller of the demand of a user and the capacity of a server.
To lower-bound the LP optimum, we construct a feasible solution to the transportation LP by 
initially placing $a_t$ on each edge of $M_t^\star$ and zero elsewhere.
These entries are feasible for the LP constraints because the edges
form a matching. Let $b_u$ and $c_v$ be the residual capacity and demand for server $u$ and user $v$, respectively. The total deficit is the same on both
sides, since the prescribed row sums and column sums both add to
one. We then add $b_uc_v/B$ to each entry $(u,v)$, giving a feasible solution to the LP. Since all weights are nonnegative, this
construction gives
\[
  \E[Z_t\mid S_t=S,\widetilde F_t=H]
  \ge a_t\sum_{(u,v)\in M_t^\star}w(u,v).
\]

For each $(u,v)\in M^\star$, the user $v$ belongs to $S_t$ with
probability $t/n$. Given any prefix containing $v$,
Lemma~\ref{core:lem:availability} shows that the $h_t$ free servers
form a uniform subset of all $D$ servers. Thus $u$ is free with
conditional probability $h_t/D$, and the edge belongs to $M_t^\star$
with probability $(t/n)(h_t/D)$. By linearity of expectation,
\[
  \E[Z_t]\ge a_t\,\frac{t}{n}\frac{h_t}{D}\,\OPT
  =\frac{\min\{t,h_t\}}{nD}\,\OPT.
\]
Summing over $t$ gives expected reward at least $\rho_n(1/D)\OPT$.

To see that this is tight, consider an instance where one give one real edge weight is one and all the other edges
have weight zero. Whenever the weight one edge belongs to $H\times S$, its mass
is at most $a_t$ by its row and column sums, and the construction
above attains this mass. Whenever the weight one edge is absent, every entry
in the LP has weight zero. Thus the lower bound on $\E[Z_t]$ is exact
at every position on this instance.
\end{proof}

\subsection{Optimizing the number of dummy servers}
\label{core:sec:choice}

Under the constraint that every real server be matched, we set $D=n$.
If some servers may be left unmatched, increasing $D$ lowers the service
probability at each position but by making it more likely that a given
real server remains free for a later arrival, potentially improves the expected reward. The next corollary presents the optimal choice of $D$ to
maximize the competitive ratio in Theorem~\ref{core:thm:main}.

\begin{corollary}
\label{core:cor:choice}
With $D=n$, the dummy-server scaled LP uses every real server and has
competitive ratio $\rho_n(1/n)=\lfloor(n+1)^2/4\rfloor/n^2\ge 1/4$.
For each $n$, a choice of $D$ maximizing the competitive ratio is
\[
  D_n^\star=\max\bigl\{n,\,2\lceil\sqrt{n(n-1)/2}\rceil-1\bigr\}.
\]
The ratio $\rho_n(1/D_n^\star)$ is at least $1-1/\sqrt{2}$ for every
$n$ and converges to this constant as $n$ grows.
\end{corollary}

The optimal choice satisfies $D_n^\star/n\to\sqrt{2}$. Since the
expected number of real matches is $nm/D$, this choice uses a fraction 
$n/D_n^\star\to 1/\sqrt{2}$ of the real servers in expectation.
Allowing the remaining servers to go unused improves the limiting
competitive ratio from $1/4$ to $1-1/\sqrt{2}$.
The proof of Corollary~\ref{core:cor:choice} is in
Appendix~\ref{app:choice}.

\subsection{Reward comparisons on individual instances}
\label{core:sec:conditional-reward}

Fix $D\ge n$, and let $F_t$ be the set of real servers still free just
before position $t$. Conditional on the unordered prefix $S_t$ and
the set $F_t$, the dummy-server scaled LP uses each $u\in F_t$ with
probability $1/(D-t+1)$. We now compare our LP based matching algorithm
with other rules that give each free real server the same probability
of being used and prove its optimality within this class of algorithms. 

\begin{proposition}
\label{core:prop:conditional-reward}
On every fixed instance $G$, the dummy-server scaled LP earns at least as
much in expectation as any online matching rule satisfying
\begin{equation}
\label{core:eq:real-use}
  \Pr(r_t\text{ is matched to }u\mid S_t=S,F_t=F)
  =\frac{1}{D-t+1}\qquad (u\in F)
\end{equation}
at every position $t$ and every pair $(S,F)$ of positive probability.
Further, there is a rule satisfying~\eqref{core:eq:real-use} that attains the
same worst-case ratio $\rho_n(1/D)$ for every admissible $(m,n,D)$
and earns strictly less than the LP on some instance.
\end{proposition}

\begin{proof}
Write $h_t=D-t+1$. Given $S_t=S$ and $F_t=F$, condition
\eqref{core:eq:real-use} determines the distribution of the next free
set : for each
$u\in F$, with probability $1/h_t$, it is $F\setminus\{u\}$  , and it remains $F$ with probability $1-|F|/h_t$.
These probabilities depend only on $t$ and $F$.

As in Lemma~\ref{core:lem:availability}, it follows by induction that
all the rules under comparison face the same distribution of
$(S_t,F_t)$. Indeed, initially $F_1=L$. Suppose the distribution of
the real free set after $t-1$ arrivals is the same for every unordered
prefix of that size and every rule. Given $S_t=S$ and $r_t=v$, the
earlier arrivals are a uniform ordering of $S\setminus\{v\}$, so the
law of $F_t$ is the same for every $v\in S$ and every rule. Thus the
current user is uniform on $S$ even given $F_t$. Applying the 
 probabilities shown above proves the induction claim after
position $t$.

Now fix $S_t=S$ and $F_t=F$. For a rule satisfying
\eqref{core:eq:real-use}, let $q_{uv}$ be the conditional probability
that $v$ is current and is matched to $u\in F$. The sum for each real-server is $1/h_t$. The difference between $1/t$ and the sum of $q_{uv}$ for a user
$v$ is the probability that $v$ is current and goes unserved. These
differences sum to $1-|F|/h_t$. Splitting each difference equally
among the $h_t-|F|$ free dummy servers gives every such server sum as $1/h_t$.
If $|F|=h_t$, every user column already sums to $1/t$. Thus $x=tq$, with
the dummy rows included, is a feasible plan in
\eqref{core:eq:augmented-prefix} with exactly the rule's conditional
expected reward. The LP earns at least this much for each $(S,F)$.
Averaging over their common distribution and summing over positions
proves the first claim.

For the second claim, we construct a rule using sampled matchings.
Given the prefix $S$ and the full free set $H$, write $h=|H|$ and
$k=\min\{t,h\}$. Independently sample $k$ users from $S$ and $k$
servers from $H$, uniformly on each side. Let $M$ be a maximum-weight
perfect matching of the samples, with ties broken by vertex labels,
and put $q_{uv}=\Pr((u,v)\in M)/k$. Each sampled vertex has exactly
one match in $M$, so each user column sums to $(k/t)/k=1/t$ and
each server row sums to $(k/h)/k=1/h$. The rule uses the feasible
plan $x=tq$ to match the current user. The induction in
Lemma~\ref{core:lem:availability} therefore applies to this rule,
and in particular it satisfies~\eqref{core:eq:real-use}.

Conditional on $S$ and $H$, the rule earns $\E[w(M)]/k$, where $w(M)$
is the weight of the sampled matching. Fix an offline optimal matching
$M^\star$. Each of its edges in $H\times S$ has both endpoints sampled
with probability $(k/h)(k/t)$. All the edges whose endpoints are
sampled can be included together in a perfect matching of the samples.
Since the weights are nonnegative,
\[
  \frac{\E[w(M)]}{k}
  \ge \frac{k}{ht}
      \sum_{(u,v)\in M^\star\cap(H\times S)} w(u,v).
\]
Since $k/(ht)=\min\{1/h,1/t\}$, this is precisely the conditional
lower bound from Section~\ref{core:sec:reward}. The rule therefore
guarantees $\rho_n(1/D)$. Its worst-case ratio is exactly
$\rho_n(1/D)$ by the first claim and the tight instance for the LP.

To see that the inequality can be strict, take $m=2$, $n=4$, and
$D=D_4^\star=5$. Let $v^*$ be the user with $w(u,v^*)=1$ for both
$u\in L$, and let all other edge weights be zero. At $t=2$, condition
on $v^*\in S_2$ and $F_2=L$. We have $\Pr(v^*\in S_2)=2/4$, and,
given any such prefix, $\Pr(F_2=L\mid S_2)=3/5$ by
Lemma~\ref{core:lem:availability}, since both real servers remain free
exactly when the first arrival was matched to one of the three dummy
servers.
Under this conditioning, $\widetilde F_2$ contains two real servers
and two dummy servers, and $\Pr(r_2=v^*\mid S_2,F_2)=1/2$. A feasible
LP plan matches $v^*$ uniformly to one of the two real servers and the
other user in $S_2$ uniformly to one of the two dummy servers. Each
free server is then used with probability $1/4$, and the plan earns
one whenever $r_2=v^*$. Thus the optimal conditional expected reward
is $1/2$.
The comparison rule takes both users in $S_2$ and samples two servers
from $\widetilde F_2$. Whenever $r_2=v^*$, the rule earns one unless
both sampled servers are dummies, which occurs with probability
$1/\binom{4}{2}=1/6$. Its conditional expected reward is therefore
$(1/2)(5/6)=5/12$. Since the conditioning event has positive probability
and the LP earns at least as much at every other prefix and real free
set, the LP earns strictly more in expectation on this instance.
\end{proof}

%% file: upper.tex
\section{Optimality under position--server fairness}
\label{core:sec:upper}

For a given $D$, the dummy-server scaled LP matches the user at each
arrival position to each particular real server with probability $1/D$
on every instance. We first determine the optimal worst-case ratio
when the platform fixes this matching probability at a common value
$p$, so that $p_{tj}(G)=p$ for every position $t$, real server $j$,
and instance $G$. We then allow the probability to depend on the
server and the instance, provided it remains the same at every arrival
position. We show that the dummy-server scaled LP with $D=D_n^\star$
attains the optimal worst-case ratio even under this more general
requirement.

\subsection{Optimal competitive ratio for a fixed per-server matching probability}

If the user at each arrival position is matched to a particular real
server with probability $p$, then that server is used with probability
$np$ over the $n$ arrivals. Since a server can be used only once, we
must have $p\le 1/n$. When $p=1/D$ for an integer $D\ge n$, the
dummy-server scaled LP attains a competitive ratio of $\rho_n(p)$.
We show that this ratio is optimal and that the platform can attain
it for every $p\in[0,1/n]$.

\begin{theorem}
\label{fair:thm:fixed}
Fix $1\le m\le n$ and $0\le p\le 1/n$. Among online algorithms
satisfying $p_{tj}(G)=p$ for every arrival position $t$, real server
$j$, and instance $G$ of this size, the optimal worst-case competitive
ratio is
\[
  \rho_n(p)=\frac1n\sum_{t=1}^n\min\{tp,\,1-(t-1)p\}.
\]
\end{theorem}

\begin{proof}
Fix an algorithm satisfying the promise and a real server $u$.
For each user $v$, let $G_v$ be the instance in which $(u,v)$ has
weight one and every other edge has weight zero. Each $G_v$ has
offline optimum one. We bound the algorithm's expected reward
averaged over these $n$ instances.

Choose $v^*$ uniformly from the $n$ users, independently of the
arrival order and the algorithm's randomness. Run the algorithm on
$G_{v^*}$ and on the all-zero instance using the same arrival order
and random choices. The two runs agree until $v^*$ arrives. Write
$T$ for the arrival position of $v^*$. Even after fixing the arrival
order and the algorithm's random choices, $v^*$ is a uniform user.
Thus $T$ is uniform on $\{1,\ldots,n\}$ and independent of the
all-zero run.

Let $s_t$ be the probability that the algorithm matches $v^*$ to $u$
given $T=t$. We bound $s_t$ in two ways. First, on every $G_v$, the
algorithm uses $u$ at position $t$ with probability $p$, so the same
holds after averaging over $v^*$. When $T>t$, the two runs agree
through position $t$. Since $T$ is independent of the all-zero run,
the probability that $T>t$ and $u$ is used at $t$ is $(n-t)p/n$.
The event that $T=t$ and $v^*$ is matched to $u$ accounts for a
further $s_t/n$. Hence
\[
  \frac{n-t}{n}\,p+\frac{s_t}{n}\le p,
  \qquad\text{so}\qquad s_t\le tp.
\]

Second, $u$ must still be free when $v^*$ arrives. Given $T=t$, the
two runs agree through position $t-1$. On the all-zero instance, the
events that $u$ is used at positions $1,\ldots,t-1$ are disjoint and
each has probability $p$, even conditional on $T=t$. Thus
$s_t\le 1-(t-1)p$. Since the weight one  edge is the only source of reward,
the expected reward averaged over $v^*$ is
\[
  \frac1n\sum_{t=1}^n s_t
  \le \frac1n\sum_{t=1}^n\min\{tp,\,1-(t-1)p\}
  =\rho_n(p).
\]
On at least one fixed instance $G_v$, the algorithm therefore earns
at most $\rho_n(p)$ in expectation.

To attain the bound for $p>0$, let $d=\lfloor 1/p\rfloor$. Since
$d\ge n$ and $1/(d+1)<p\le 1/d$, the platform can choose
$D\in\{d,d+1\}$ at random before the first arrival so that
$\E[1/D]=p$. It then runs the dummy-server scaled LP with $D-m$ dummy
servers. Conditional on $D$, Theorem~\ref{core:thm:main} gives matching
probability $1/D$ for each position and real server, and expected
reward at least $\rho_n(1/D)\OPT(G)$ on every instance $G$.

The $t$th summand of $\rho_n$ changes slope only at $1/(2t-1)$.
Since $d$ and $d+1$ are consecutive integers, no such breakpoint lies
strictly between $1/(d+1)$ and $1/d$. Thus $\rho_n$ is affine on
this interval, and
\[
  \E[\rho_n(1/D)]=\rho_n(\E[1/D])=\rho_n(p).
\]
Averaging over $D$ gives both the promised matching probability $p$
and the competitive ratio $\rho_n(p)$. For $p=0$, leaving every user
unmatched attains $\rho_n(0)=0$.
\end{proof}

\subsection{Instance-dependent matching probabilities with one server}

With one server, arrival-time IC requires the same matching probability
at every position of a given instance, but this probability may vary
across instances. The upper bound in Section~4.1 used the same $p$ on
the all-zero instance and on each instance with a single positive
edge. We now show that allowing these probabilities to differ gives
the same optimal worst-case ratio.

\begin{theorem}
\label{core:thm:upper}
With one server and $n$ users, the optimal worst-case competitive ratio
under arrival-time IC is
$\max_{0\le p\le 1/n}\rho_n(p)=\rho_n(1/D_n^\star)$.
If the server must be used on every run, the optimal ratio is
$\rho_n(1/n)$.
\end{theorem}

\begin{proof}
If the server must be used on every run, the matching probabilities
at the $n$ positions sum to one. Arrival-time IC makes them equal,
so each is $1/n$ on every instance. Theorem~\ref{fair:thm:fixed}
gives the upper bound $\rho_n(1/n)$, which the dummy-server scaled LP
attains with $D=n$.

Now suppose the server may go unused. For $n=1$, matching the only
user is optimal, so assume $n\ge2$. Fix an arrival-time IC algorithm
and a set of $n$ users. Write $p(z)$ for the probability that the
algorithm matches the first user when their identity is drawn
uniformly from this set and their edge weight is $z$. This probability
averages over the user's identity and the algorithm's random choices.
On the instance where all users have value $z$, arrival-time IC gives
matching probability $p(z)$ at every position. Hence $np(z)\le1$.

Fix $z>0$ and $K>1$, to be chosen below. For each user $v$, form the
instance in which $v$ has value $Kz$ and every other user has value
$z$. Choose the high-value user $v^*$ uniformly from the $n$ users,
independently of the arrival order and the algorithm's randomness.
Let $T$ be the arrival position of $v^*$. Compare the run on this
instance with the run on the all-$z$ instance using the same arrival
order and random choices. Conditional on any such order and choices,
$v^*$ is a uniform user, so $T$ is uniform and independent of the
all-$z$ run.

On each of the $n$ instances, arrival-time IC gives the same matching
probability at every position. Let $q$ be this probability averaged
over the $n$ instances. We can compute $q$ at the first arrival.
The first user has value $Kz$ with probability $1/n$ and value $z$
otherwise. In either case their identity is uniform, so
\begin{equation}
\label{core:eq:commonq}
  nq=p(Kz)+(n-1)p(z).
\end{equation}

Let $s_t$ be the probability of matching $v^*$ given $T=t$. When
$T>t$, the two runs agree through position $t$. Thus the probability
that $T>t$ and the server is used at $t$ is $(n-t)p(z)/n$. Matching
$v^*$ at $t$ accounts for a further $s_t/n$. Their sum is at most $q$,
so~\eqref{core:eq:commonq} gives
\[
  s_t\le nq-(n-t)p(z)=tp(z)+p(Kz)-p(z).
\]
Also, given $T=t$, the two runs agree through position $t-1$. The
server is then still free with probability $1-(t-1)p(z)$, which gives
the second bound $s_t\le 1-(t-1)p(z)$.

The only change from the fixed-$p$ bound is the extra term
$p(Kz)-p(z)$. To control it, fix $0<\varepsilon<1$ and choose $z>0$
such that $p(z)>\sup_{x>0}p(x)-\varepsilon$. Then
\begin{equation}
\label{core:eq:adjacent}
  p(Kz)-p(z)\le\varepsilon
\end{equation}
for every $K>1$. In particular, we can take $K=1/\varepsilon$, so
that matching any user other than $v^*$ earns only a fraction
$\varepsilon$ of the offline optimum $Kz$.

Combining the two bounds on $s_t$ and averaging over $T$ now gives
\[
  \Pr(v^*\text{ is matched})
  =\frac1n\sum_{t=1}^n s_t
  \le \frac1n\sum_{t=1}^n
      \min\{tp(z),\,1-(t-1)p(z)\}+\varepsilon
  =\rho_n(p(z))+\varepsilon.
\]
A match with any other user adds at most $\varepsilon$ to the expected
reward divided by $Kz$. Thus on at least one of the $n$ fixed instances
the ratio is at most $\max_{0\le p\le1/n}\rho_n(p)+2\varepsilon$.
Letting $\varepsilon$ tend to zero proves the upper bound.
Corollary~\ref{core:cor:choice} shows that the dummy-server scaled LP
attains it with $D=D_n^\star$.
\end{proof}

\subsection{Optimality for arbitrary market sizes}

With several real servers, position--server fairness allows each server
to have its own matching probability on each instance. To obtain an
upper bound for a fixed market size $(m,n)$, we consider instances in
which only one server has edges of positive weight. The reward then
depends entirely on which user is matched to that server, and every
arrival position must have the same probability of receiving it.

\begin{theorem}
\label{fair:thm:market}
Fix $1\le m\le n$. Under position--server fairness, the optimal
worst-case competitive ratio is $\rho_n(1/D_n^\star)$, even when the
matching probability $p_j(G)$ may depend on the real server $j$ and
the instance $G$. If the platform must use every real server on every
run, the optimal ratio is
$\rho_n(1/n)=\lfloor(n+1)^2/4\rfloor/n^2$. The dummy-server scaled LP
attains these ratios with $D=D_n^\star$ and $D=n$, respectively.
\end{theorem}

\begin{proof}
Fix an algorithm $\mathcal A$ satisfying position--server fairness
for $m$ real servers and $n$ users. We use $\mathcal A$ to construct
a one-server algorithm. Given a one-server instance with server $u$,
add $m-1$ real servers whose edges all have weight zero, and run
$\mathcal A$ on the enlarged instance as the users arrive. Whenever
$\mathcal A$ matches a user to $u$, make that match in the one-server
instance. In every other case, leave the user unmatched.

By position--server fairness of $\mathcal A$, every arrival position
has the same probability of a match with $u$ on this instance. The
one-server algorithm is therefore arrival-time IC. The two algorithms
earn the same reward on every run, and the offline optimum in both
instances is the largest edge weight at $u$. Moreover, if $\mathcal A$
uses all $m$ real servers on every run, the one-server algorithm always
uses $u$. Thus both upper bounds in Theorem~\ref{core:thm:upper} apply
to $\mathcal A$. Theorem~\ref{core:thm:main} and
Corollary~\ref{core:cor:choice} show that the dummy-server scaled LP
attains them.
\end{proof}

Under position--server fairness, the two optimal ratios converge to
$1-1/\sqrt{2}$ and $1/4$, respectively, even along the sequence of
balanced markets $m=n$. Under ordinary arrival-time IC, the one-server
case makes these constants sharp as guarantees over all market sizes.
The reduction leaves open whether better guarantees are possible
under ordinary arrival-time IC for balanced markets alone. To see
where the reduction uses fairness for each server, consider an
algorithm that matches every user in a balanced market with $m=n\ge2$
and always gives server $u$ to the first arrival. Every position is
served with probability one, but the induced one-server algorithm
matches only the first arrival.

%% file: capacities.tex
\section{Servers with capacity $B_i \geq 1$}
\label{cap:sec}

Suppose server $u_i$ can serve up to $B_i$ users, where each $B_i$ is
a positive integer and $B=\sum_{i=1}^m B_i\le n$. We replace $u_i$
by $B_i$ copies, each with the same edge weights as $u_i$, add $n-B$
dummy servers, and run the dummy-server scaled LP with $D=n$.
Replacing each server by its copies preserves the offline optimum,
since any set of at most $B_i$ users matched to $u_i$ can be matched
to distinct copies for the same reward.

The unit-capacity result already guarantees a competitive ratio of
at least $1/4$. To see why the guarantee improves with capacity,
consider a user whom the offline optimum matches to $u_i$. Even if
the particular copy used by the optimum is already taken, any free
copy of $u_i$ gives the same reward. By considering all copies of
$u_i$ together, we obtain a ratio that approaches one as the smallest
capacity grows. The dependence on the smallest capacity is of the same
order as in \citet{chan}, and our algorithm also gives every arrival
position the same probability of a match with each particular server.

\begin{theorem}
\label{cap:thm}
Let $B_{\min}=\min_{1\le i\le m}B_i$. With $D=n$, the dummy-server
scaled LP uses all $B$ units of real capacity on every run. At each
position, it matches the arriving user to server $u_i$ with probability
$B_i/n$ and to some real server with probability $B/n$. Its worst-case
competitive ratio is at least
\[
  \max\left\{\frac14,\,1-\frac{\pi}{2\sqrt{B_{\min}}}\right\}.
\]
\end{theorem}

\begin{proof}
The $n$ arrivals use all $B$ real copies and all $n-B$ dummy servers.
By Theorem~\ref{core:thm:main}, each position has probability $1/n$ of
a match with each copy. Summing over the copies of $u_i$ gives $B_i/n$,
and summing over all real copies gives $B/n$. The unit-capacity
guarantee on the copies gives the ratio $\rho_n(1/n)\ge1/4$.

Fix an offline optimum that uses all $B$ units of real capacity. Such
an optimum exists because the graph is complete, all weights are
nonnegative, and $B\le n$. Let $W_i$ be the total reward of the $B_i$
users it matches to $u_i$. At position $t$, let $N_i$ count how many
of these users belong to $S_t$, and let $H_i$ count how many copies
of $u_i$ are among the $h=n-t+1$ servers still free.

Condition on $S_t$ and $\widetilde F_t$. As in
Section~\ref{core:sec:reward}, the joint matching probabilities
$q_{uv}=x_{uv}/t$ have column sum $1/t$ for each user and row sum
$1/h$ for each free copy. Thus the $N_i$ users have total column mass
$N_i/t$, and the $H_i$ copies have total row mass $H_i/h$. We can put
\[
  c_i=\min\{N_i/t,\,H_i/h\}
\]
on edges between these users and copies by dividing this mass equally
among the $N_iH_i$ edges whenever both counts are positive. If either
count is zero, then $c_i=0$. We can do this for every server at once,
since the groups of users in the offline matching are disjoint. The
remaining row and column deficits have equal totals, so completeness
allows us to fill them without decreasing the reward.

By Lemma~\ref{core:lem:availability}, the free set is a uniform
$h$-element subset of the $n$ servers, independently of the prefix.
Hence, conditional on $N_i$ and $H_i$, the $N_i$ users are a uniform
subset of the $B_i$ users the optimum matches to $u_i$. When $N_i>0$,
their expected average weight at $u_i$ is $W_i/B_i$. Since the plan
divides $c_i$ equally among these users, the mass placed at $u_i$ in
this way contributes $(W_i/B_i)\E[c_i]$ in expectation. The LP chooses
an optimal plan, so its expected reward at $t$ is at least
\[
  \sum_{i=1}^m \frac{W_i}{B_i}\,\E[c_i].
\]

It remains to bound $\E[c_i]$. Both $N_i/t$ and $H_i/h$ have mean
$B_i/n$. Since both counts come from sampling without replacement,
the hypergeometric variance bounds give
\[
  \operatorname{Var}(N_i/t)
    \le \frac{B_i}{n^2}\frac{n-t}{t},
  \qquad
  \operatorname{Var}(H_i/h)
    \le \frac{B_i}{n^2}\frac{n-h}{h}.
\]
Using $\min\{a,b\}=(a+b-|a-b|)/2$, we have
$\E[c_i]=B_i/n-\frac12\E|N_i/t-H_i/h|$. The expected absolute
difference is at most the sum of the expected absolute deviations
from the common mean, each of which is at most the corresponding
standard deviation. Therefore
\[
  \E[c_i]\ge \frac{B_i}{n}
  -\frac{\sqrt{B_i}}{2n}
   \left(\sqrt{\frac{n-t}{t}}+\sqrt{\frac{n-h}{h}}\right).
\]

As $t$ runs from $1$ to $n$, $h=n-t+1$ takes the same values in
reverse order, so the two square roots have the same sum. Since
$x\mapsto\sqrt{(1-x)/x}$ is decreasing on $(0,1]$,
\[
  \frac1n\sum_{t=1}^n\sqrt{\frac{n-t}{t}}
  \le \int_0^1\sqrt{\frac{1-x}{x}}\,dx=\frac{\pi}{2}.
\]
Summing over positions, the contribution from $u_i$ to the reward
bound is therefore at least $W_i(1-\pi/(2\sqrt{B_i}))$. Finally,
$\sum_iW_i=\OPT(G)$ and $B_i\ge B_{\min}$ for every $i$, which gives
the claimed ratio.
\end{proof}

%% file: experiments.tex
\section{Experiments}
\label{sec:experiments}

In this section we conduct numerical experiments to compare the Block-Secretary algorithm of 
\citet{wine} with our proposed dummy-server scaled LP on the same instances. To compare with algorithms whose
service probability varies with arrival position, we include the $1/e$-competitive algorithm of \citet{krtv} and the scaled packing LP
of \citet{pbd}.

Our main comparison uses $D=n$, which we call the \emph{full-use LP}.
At every market size we test, both algorithms use all $m$ servers with probability 1, and give each arrival position service probability $m/n$.
In a balanced market, both algorithms match every user, so any
difference in reward comes from the realized matching between all the users and servers. When
$m<n$, the algorithms can also differ in which users they serve.

We also run the dummy-server scaled LP with $D=D_n^\star$, the choice
that maximizes its worst-case guarantee. Figure~\ref{fig:welfare-fairness}
labels this choice \emph{optimal $D$}. We label the algorithm of  \citet{krtv} by \textit{sample-and-match} and the scaled packing LP
of \citet{pbd} by \emph{Primal Beats Dual} in the figure.

\subsection{Experimental design}

We consider three market sizes, $(m,n)=(6,6),(4,8)$, and $(3,9)$.
The corresponding block sizes for Block-Secretary are one, two, and
three, and the values of $D_n^\star$ are $7$, $11$, and $11$.
For each market size we generate 30 independent reward matrices from
each of three designs. We evaluate all five algorithms on each of the
resulting 270 matrices.

\paragraph{Reward matrices.}
In the \emph{dense} design, we draw every edge weight independently
and uniformly from $[0.01,1]$. In the other two designs, we first draw
independent background weights uniformly from $[0.001,0.01]$. Index
users and servers from zero. In the \emph{private-server} design, we
add $1+i/m$ to the weight of the edge from user $i$ to server $i$ for
$i=0,\ldots,m-1$. Each server thus has one high-weight edge, and these
edges have distinct users. In the \emph{common-server} design, we add
an independent uniform draw from $[0.5,1]$ to every user's weight at
server zero. For each user $j$ whose index is not divisible by three,
we also add an independent uniform draw from $[0.20,0.65]$ to their
weight at server $1+(j\bmod(m-1))$. Thus all users have a valuable
edge to the same server, and some have a valuable second choice.

\paragraph{Reward and service probabilities.}
On each matrix $G$, we divide the expected reward of an algorithm by
$\OPT(G)$ before averaging across matrices, so each matrix receives
equal weight. Write $p_t(G)$ for the probability that the algorithm
serves the user at position $t$. The largest gain in service
probability a user can obtain by changing position is
$\max_t p_t(G)-\min_t p_t(G)$. We normalize this gain by $m/n$, the
average service probability when all servers are used, and report the
\emph{normalized service gap}
\[
  \Delta(G)=\frac{n}{m}\bigl(\max_t p_t(G)-\min_t p_t(G)\bigr).
\]
We also compute the average service probability
$\bar p(G)=n^{-1}\sum_{t=1}^n p_t(G)$, since algorithms with zero
gap can offer different levels of service. For example, in the
$(3,9)$ market, Block-Secretary and the full-use LP serve each
position with probability $1/3$, while the LP with $D_9^\star=11$
serves each position with probability $3/11$.

\paragraph{Computing the expectations.}
The markets are small enough to average over arrival orders and
algorithmic random choices on each fixed matrix. For sample-and-match,
we leave the first $\lfloor n/e\rfloor$ users unmatched and enumerate
the possible next users and matches thereafter. For Block-Secretary,
we also average over the order within each block and the choice of
the user to serve. Its initial random phase consists of one block
when $m=6$ and no blocks when $m=4$ or $m=3$.

For either choice of $D$, the objective in~\eqref{core:eq:augmented-prefix}
already averages over the $t$ users in the prefix. Its optimal value
is therefore the conditional expected reward at position $t$.
By Lemma~\ref{core:lem:availability}, we can compute the expected
reward by averaging this value over a uniform $t$-element prefix and
an independent uniform set of $D-t+1$ free servers, then summing
over $t$.

For the scaled packing LP, we must also account for the possibility
that the proposed server has already been used. Among optimal plans
we choose one with maximum total matching mass, breaking any remaining
ties using only the unordered prefix. At position $s$, every server
row then sums to $s/n$. Indeed, a row below capacity would leave a
column below capacity as well, since the total row capacity $ms/n$
is at most the total column capacity $s$. Increasing their common
entry would increase total mass without decreasing reward. Averaging
over the last user in the prefix, each server is therefore proposed
with probability $(s/n)/s=1/n$.

Fix the prefix at $t$, the current user, and their proposed server
$u$. Reveal the earlier arrivals and proposals in reverse order. At
each earlier position $s$, these revelations determine the unordered
prefix of size $s$ and leave its last user uniform, since later
proposals depend only on their respective prefixes, current users,
and fresh randomness. Thus the conditional probability of avoiding
$u$ at each earlier position is $1-1/n$. The first proposal to $u$
is accepted, so $u$ is free at $t$ with probability $(1-1/n)^{t-1}$.
It follows that $p_t(G)=(m/n)(1-1/n)^{t-1}$. To obtain the expected
reward at $t$, we multiply the mean prefix LP value by
$(1-1/n)^{t-1}/t$.

We checked the expected rewards of all five algorithms by direct
enumeration on nine pilot matrices, one per market size and design.
For both choices of $D$, we also checked that omitting the zero-weight
dummy rows in the computation gave the same value as solving the LP
with those rows present. The confidence intervals below reflect
variation across the 30 independent matrices of each size and design.

\subsection{Expected reward and the service gap}

\begin{figure}[!tbp]
\centering
\includegraphics[width=\linewidth]{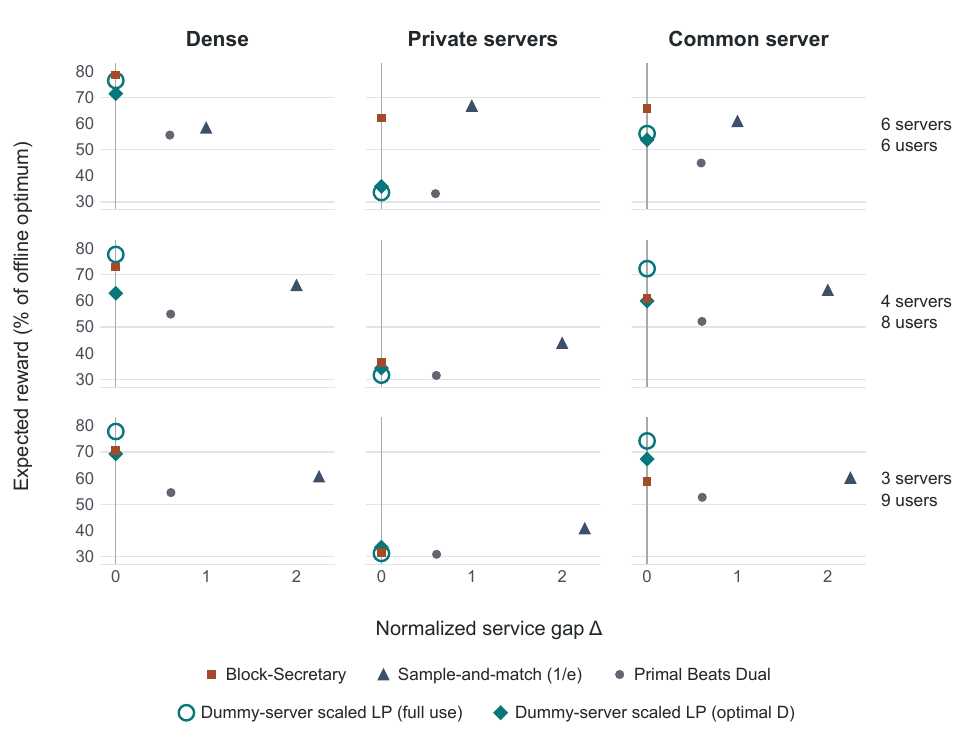}
\caption{Expected reward as a fraction of the offline optimum versus
the normalized service gap $\Delta$. Rows give market sizes and columns
give reward designs. Each point is the mean for one algorithm over
30 independent matrices. Across the 45 mean rewards, the widest
pointwise 95\% Student $t$ confidence interval has total width
3.31 percentage points of the offline optimum.}
\label{fig:welfare-fairness}
\end{figure}

\begin{table}[tbp]
\centering
\caption{Block-Secretary reward minus full-use LP reward, in
percentage points of the offline optimum. Each entry gives the mean
of the 30 paired differences and its pointwise 95\% Student $t$
confidence interval. Positive values favor Block-Secretary.}
\label{tab:experiments}
\small
\begin{tabular}{@{}lccc@{}}
\hline
$(m,n)$ & Dense & Private servers & Common server\\
\hline
$(6,6)$ & $2.17\ [1.19,3.15]$ & $28.478\ [28.474,28.482]$ & $9.56\ [8.74,10.38]$\\
$(4,8)$ & $-4.80\ [-5.67,-3.93]$ & $4.70\ [4.52,4.89]$ & $-11.41\ [-12.15,-10.68]$\\
$(3,9)$ & $-7.30\ [-8.14,-6.46]$ & $0.35\ [0.05,0.64]$ & $-15.47\ [-15.99,-14.96]$\\
\hline
\end{tabular}
\end{table}

Table~\ref{tab:experiments} compares the two algorithms that use all
servers. Block-Secretary earns more on average in all three
private-server markets. In the dense and common-server designs, it
earns more in the balanced market, while the full-use LP earns more
at both imbalanced sizes. The comparison can reverse even with the
market size and service probabilities held fixed. With four servers
and eight users, Block-Secretary earns $4.70$ percentage points more
in the private-server design, while the full-use LP earns $11.41$
points more in the common-server design.

The largest difference occurs in the balanced private-server market.
Block-Secretary earns $0.621$ of the offline optimum on average,
compared with $0.336$ for the full-use LP. After one initial random
match, Block-Secretary matches each subsequent user to their private
server whenever it is free. The LP faces an additional restriction
even when that server is free. For example, at $t=2$ each free
server's row sums to $2/5$, so the current user can receive their
private server with probability at most $2/5$. Since both algorithms
match every user, the difference in reward is entirely due to the
choice of partners. The confidence interval is particularly narrow
here because the large increments on private edges are fixed across
matrices and only the small background weights vary.

Figure~\ref{fig:welfare-fairness} also shows what the other algorithms
earn in this market. Sample-and-match leaves the first two users
unmatched and matches each of the remaining four to their private
server. It earns $2/3$ of the offline optimum in expectation, with a
normalized service gap of one. The scaled packing LP earns $0.332$
on average and has a gap of $0.598$.

In the $(3,9)$ common-server market, the full-use LP earns $0.742$ of
the offline optimum on average, compared with $0.587$ for
Block-Secretary, $0.601$ for sample-and-match, and $0.527$ for the
scaled packing LP. Block-Secretary uses exactly one server in each
block of three arrivals. The full-use LP can serve two users in one
block and none in another, while still giving each position the same
service probability of $1/3$. Here the two rules can differ both in
which users they serve and in which user receives the common server.

Finally, choosing $D=D_n^\star$ improves the LP's mean reward over
$D=n$ in all three private-server markets, by $2.33$, $2.71$, and
$2.38$ percentage points at the three respective sizes. In all six
dense and common-server markets, the full-use LP earns more. Both
choices give zero service gap. Increasing $D$ changes how many users
are served in expectation, and the effect on reward depends on the
edge weights.

%% file: appendix.tex
\begin{APPENDICES}
\renewcommand*{\theHsection}{app.\Alph{section}}

\section{Choosing the number of dummy servers}
\label{app:choice}

\begin{proof}[Proof of Corollary~\ref{core:cor:choice}]
When $D=n$, the $n$ arrivals use all $n$ servers. Substituting $D=n$
in~\eqref{core:eq:guarantee} gives
\[
  \rho_n(1/n)
  =\frac{1}{n^2}\sum_{t=1}^n\min\{t,n-t+1\}
  =\frac{\lfloor(n+1)^2/4\rfloor}{n^2}\ge\frac14.
\]

We now maximize $\rho_n(p)$ over $0\le p\le 1/n$. For $n=1$, we have
$\rho_1(p)=p$, so $D_1^\star=1$. Suppose $n\ge2$ and write
$a=\sqrt{n(n-1)/2}$. In~\eqref{core:eq:scalar}, the $t$th summand
equals $tp$ when $(2t-1)p\le1$ and $1-(t-1)p$ otherwise. Thus the
positions that use the first expression form an initial segment.
Minimizing over its length $j$ gives
\begin{equation}
\label{app:eq:choice-split}
\begin{aligned}
  n\rho_n(p)
  &=\min_{j\in\{0,\ldots,n\}}
    \left\{\sum_{t=1}^j tp+
    \sum_{t=j+1}^n\bigl(1-(t-1)p\bigr)\right\}\\
  &=\min_{j\in\{0,\ldots,n\}}\bigl\{n-j+(j^2-a^2)p\bigr\}.
\end{aligned}
\end{equation}

While the first $j$ positions use $tp$, the slope of $n\rho_n(p)$ is
$j^2-a^2$. As $p$ increases past $1/(2j-1)$, position $j$ switches
to the second expression, and the slope decreases to $(j-1)^2-a^2$.
For $j=\lceil a\rceil$, the slope is nonnegative just before the
switch and negative just after it. Hence a maximizer on $[0,1/n]$ is
\[
  p^\star=\min\left\{\frac1n,\frac{1}{2\lceil a\rceil-1}\right\}.
\]
Its reciprocal is the integer $D_n^\star=\max\{n,2\lceil a\rceil-1\}$,
so this choice of $D$ attains the maximum over the full interval.

To bound the value at the maximum, take $p=1/(2a)$, which is feasible
since $2a\ge n$. At this value, the expression inside the minimum
in~\eqref{app:eq:choice-split} is $n-a+(j-a)^2/(2a)$, so
$n\rho_n(p^\star)\ge n-a$. For an upper bound, take $j=\lfloor a\rfloor$
in~\eqref{app:eq:choice-split}. Since $j^2-a^2\le0$, this gives
$n\rho_n(p)\le n-\lfloor a\rfloor$ for every feasible $p$. Therefore
\[
  1-\frac{a}{n}
  \le \rho_n(1/D_n^\star)
  \le 1-\frac{\lfloor a\rfloor}{n}.
\]
The lower bound is at least $1-1/\sqrt{2}$ because
$a/n=\sqrt{(n-1)/(2n)}$. The two bounds differ by less than $1/n$
and both converge to $1-1/\sqrt{2}$.
\end{proof}

\end{APPENDICES}